\documentclass[aps,ajp,reprint,amsmath,amssymb]{revtex4-2}

\setcitestyle{super}          

\usepackage[utf8]{inputenc}       
\usepackage[english]{babel}
\usepackage[pdftex]{graphicx}
\usepackage{epstopdf}
\usepackage{subfigure}            
\begin{document}

\makeatletter
\def\@biblabel#1{\textsuperscript{#1}}  
\makeatother

\title{Scattering and Capture of a Point Charge by an Isolated Conducting Sphere}
\author{Boris A. Knyazev}
\thanks{Electronic mail: b.a.knyazev@gmail.com; ORCID: 0000-0003-4187-3249}
\affiliation{Retired Professor of Physics, Brooklyn, NY 11230, USA}
\author{Valery S. Cherkassky}
\thanks{Electronic mail: v.s.cherk@gmail.com}
\affiliation{Independent researcher, Nahariya, 2238032, Israel}
\date{\today}

\begin{abstract}
The motion of a classical point charge near an isolated, uncharged conducting sphere provides a teaching example for an intermediate or advanced undergraduate course in electromagnetism. A conservative electroquasistatic treatment illustrates the method of images and highlights the factor of one half in the polarization energy. The polarization effective potential has no minimum and supports no
stable bound orbits. At the threshold between capture and scattering, 
an incoming charge approaches an unstable circular orbit
asymptotically. Expressing the equations in dimensionless form shows
that $\varepsilon\rho^2$ controls the effective-potential curve,
whereas the dimensionless incident energy $\varepsilon$ and impact
parameter $\rho$ remain independent parameters. The critical impact parameter determines the collision cross section, and numerical trajectories illustrate capture and scattering on either side of the threshold.
\end{abstract}

\maketitle

\section{Introduction}
The interaction between a point charge and a conducting sphere
is a standard problem in introductory electrostatics, illustrating
the calculation of surface charge distributions and electric
fields.\cite{Jackson2021} The sphere may be grounded or isolated,
charged or neutral; these problems are typically solved using
the method of images.\cite{FeynmanII,batygin1978problems} In advanced courses, students can extend the problem by studying the motion of the point charge near the sphere.

Earlier studies have addressed complementary aspects of this
problem. Banerjee, Taylor, and Banerjee analyzed electrostatic
orbits near a conducting sphere with prescribed net
charge.\cite{Banerjee2009} Draine and Sutin derived the
neutral-sphere polarization potential and collision cross section
in the context of grain charging in space.\cite{DraineSutin1987} Flower and Middleton compared the classical collision cross section for electrons incident on neutral grains with a quantum-mechanical momentum-transfer cross section.\cite{Flower2004}
Pevzner and Pevzner calculated trajectories for the special case
of a grounded conducting sphere.\cite{Pevzner2011}

Here we study the motion of a point charge near an isolated,
neutral conducting sphere polarized by that charge. In the core exercise, students use the method of images to derive the polarization energy, including the factor of one half. They then use the effective potential to find the threshold between capture and scattering. The exercise is suitable for classroom discussion or homework.

The intended audience is instructors of intermediate and advanced undergraduate electromagnetism. The analytical exercise assumes that students are familiar with the method of images, angular momentum, and effective potentials. For students familiar with numerical methods for ordinary differential equations, the trajectory calculations in Mathematica provide an optional extension.

We use Gaussian units to keep the electrostatic and mechanical equations compact.

\section{Analytical solution}
\subsection{Problem Statement}
The starting point for this study is Problem~P.32 of
Meledin and Cherkassky,\cite{meledin2003} which treats electron capture
by a fixed, neutral conducting sphere. The same book treats small-angle
scattering at large impact parameters in Problem~P.33, including the
case of an isolated conducting sphere. Here, capture means that the trajectory reaches the sphere’s surface in the idealized model.

We begin by considering the following problem:
\begin{quote}
Determine the condition for the capture of a classical
point charge (charge $q$, mass $m$), incident from infinity with speed
$v_\infty \ll c$, by an uncharged, isolated, perfectly conducting sphere
of radius $a$ and mass $M \gg m$.\\
\end{quote}

We fix the center of the sphere at the origin and neglect gravity. In the electroquasistatic approximation,\cite{Larsson2007} both the time for an electromagnetic disturbance to propagate across the sphere and the time for the induced surface charge to redistribute are assumed to be short compared with the time over which the moving point charge appreciably changes the applied field at the sphere. We therefore use the equilibrium surface-charge distribution of the isolated, neutral sphere for each instantaneous position of the point charge. We assume that the speed remains nonrelativistic ($v_{\max}\ll c$) over the portion of the trajectory considered and that the electric field due to magnetic induction and the magnetic force on the point charge are negligible. We also assume that radiation and dissipation in the conductor produce negligible cumulative changes in the mechanical energy and angular momentum. We represent the induced charge by a continuous surface charge density and assume that this description remains valid down to the smallest charge–surface separation considered.

\begin{figure}
\centering
\includegraphics[width=8.4cm]{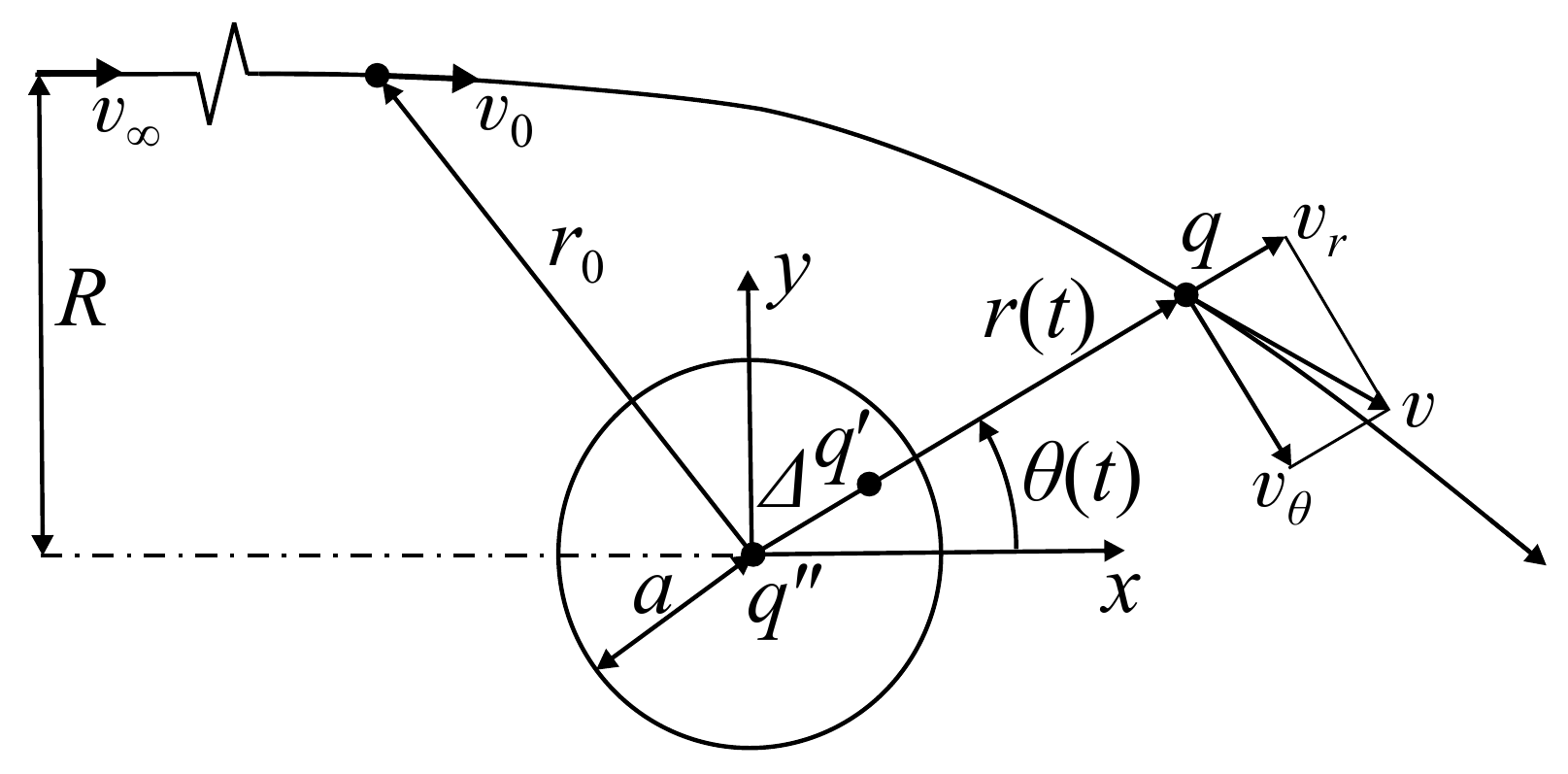}
\caption{Scattering of a point charge by a conducting sphere. $R$ is the impact parameter of the incoming particle, $v_\infty$ its incident speed, and $q$ its charge. The image charges $q^{\prime}$ and $q^{\prime \prime }$ are separated by a distance $\Delta$. The sphere has radius $a$, and $r(t)$ is the distance of the particle from the center of the sphere.
The instantaneous speed satisfies $v^2=v_r^2+v_\theta^2$,
where $v_r=\dot r$ and $v_\theta=r\dot\theta$
are the signed polar velocity components.
 $r_0$ and $v_0$ are the initial distance from the origin and initial velocity for the numerical calculation of point-charge trajectories in Section IV.}
\label{fig:scheme}
\end{figure}

Within this model, students can use the familiar electrostatic solution at
each instant. For a point charge at distance $r>a$ from the center of the
sphere, the induced surface charge can be represented by two image charges,\cite{Jackson2021}
\begin{equation*}
 q'=-\frac{aq}{r},\qquad q''=\frac{aq}{r},
 \qquad \Delta=\frac{a^2}{r}.
\end{equation*}
The image charge $q'$ lies on the line joining the center of the sphere to the point charge, at a distance $\Delta$ from the center. The image charge $q''$ lies at the center (see Fig.~\ref{fig:scheme}). We refer to the external point charge $q$ as the ``real'' charge, to distinguish it from the image point charges $q'$ and $q''$. Of course, the induced surface charges on the sphere are also real, but this terminology should not cause confusion. The real charge and $q'$ make the total
potential on the spherical surface zero. The central image charge then adds
a spatially uniform surface potential,
\begin{equation}
 \varphi_{\mathrm{s}}(t)=\frac{q''(t)}{a}=\frac{q}{r(t)}.
 \label{eq:surface}
\end{equation}
Thus, the isolated sphere remains equipotential but is generally not at zero
potential, and its potential changes as the external charge moves. The
nearer image charge $q'$ attracts the real charge, whereas the central image
$q''$ produces a weaker repulsive contribution; their sum is inward for
every $r>a$ and for either sign of $q$.

\subsection{Electrostatic Potential Energy}
For a point charge near an initially neutral conducting sphere, the polarization energy is $ q\varphi_{\text{ind}}/2$, where $\varphi_{\text{ind}}$ is the electrostatic potential produced by the induced surface charges at the position of the real charge. Since this result is important to the problem considered in this paper, we review the origin of the factor of one half below.

Let $U(r)$ denote the electrostatic
potential energy of the charge--sphere system, with $U(\infty)=0$.
The force on the point charge is central and conservative: it acts along
the radius and has radial component $qE_r=-dU/dr$. Consequently, the
mechanical energy and the angular momentum about the sphere center are
conserved, and the trajectory is planar. The conservation of energy and angular momentum gives
\begin{equation}
U(r) + \frac{m{v_\theta}^2}{2} + \frac{m{v_r}^2}{2} = \frac{m{v_\infty}^2}{2},
\label{eq:energy1}
\end{equation}
\begin{equation}
m{v_\infty}R = -m{v_\theta}r.
\label{eq:momentum1}
\end{equation}
Here $R$ is the impact parameter---the perpendicular distance from the center of the sphere to the  unperturbed point charge trajectory at infinity. We take the incoming velocity along the positive $x$ direction and the impact parameter on the positive $y$ side, so that $L_z=-mv_\infty R$ and $v_\theta<0$.

An important pedagogical subtlety concerns the calculation of the  electrostatic potential energy $U(r)$ of the charge--sphere system. At the position of the real charge, the potential produced by the induced surface charge is
\begin{equation}
 \varphi_{\text{ind}} = \frac{q'}{r-\Delta} + \frac{q''}{r}
 = -\frac{qa^3}{r^2(r^2-a^2)} .
 \label{eq:phi}
\end{equation}
A tempting but incorrect identification is
\begin{equation}
 U(r) = q\varphi_{\text{ind}} . \qquad \text{(incorrect)}
 \label{eq:U(r)incorrect}
\end{equation}

The image charges represent the induced surface charge; they are not
independent physical charges. As the real charge moves, both image charges change in magnitude, and the position of \(q'\) also changes.
The potential energy $U(r)$ must account for the
complete electrostatic configuration, not just for the interaction between
the point charge and the induced surface charge.
With $U(\infty)=0$, the potential energy $U(r)$ is the work done by an external agent against the electric force in bringing the point charge from infinity to $r$ without a net change in kinetic energy:
\begin{equation}
 U(r) = -q\int_{\infty}^{r} E_r(r')\,dr',
 \label{eq:U(r)}
\end{equation}
where $E_r$ is the radial component of the field produced by the
induced surface charge at the position of the point charge:
\begin{equation}
 E_r = \frac{q'}{(r-\Delta)^2} + \frac{q''}{r^2}
 = aq\left[\frac{1}{r^3}-\frac{r}{(r^2-a^2)^2}\right].
 \label{eq:E_r}
\end{equation}
Substituting Eq.~(\ref{eq:E_r}) into Eq.~(\ref{eq:U(r)})
and performing the integration yields the correct expression
for the potential energy:
\begin{equation}
 U(r) = -\frac{q^2a^3}{2r^2(r^2-a^2)}
 = \frac12 q\varphi_{\text{ind}}.
 \label{eq:U_r}
\end{equation}

The quantity
$q\varphi_{\text{ind}}$ is the interaction energy between the point charge
and the induced surface charge, calculated using the images. The complete
electrostatic potential energy of the charge--sphere system also includes
the energy of the induced surface charge distribution itself. This
contribution is positive and partly offsets the negative interaction energy
between the point charge and the surface charge. The work calculation above
accounts for both contributions and gives
$U=\tfrac12q\varphi_{\text{ind}}$.

This factor of one half is not specific to spherical geometry. For a system
consisting of a single external point charge and one or more neutral or
grounded perfect conductors of arbitrary shape, the relation
$U=\tfrac12 q\varphi_{\mathrm{ind}}$ follows generally from the electrostatic
energy functional. Diaz et al.\cite{Diaz2006} and Taddei et al.\cite{Taddei2009} give detailed derivations.

\subsection{Effective Potential}

Having established the electrostatic potential energy $U(r)$ of the completecharge--sphere system, we now use it to connect the image-charge construction with the familiar central-force formulation of classical mechanics.\cite{Taylor2005}  Using Eqs.~(\ref{eq:energy1}) and (\ref{eq:momentum1}) to eliminate $v_\theta$ from
the energy equation gives
\begin{equation}
 \frac{m v_r^2}{2}+U_{\mathrm{eff}}(r)
 =\frac{m v_\infty^2}{2},
 \label{eq:energy_cons}
\end{equation}
where
\begin{equation}
 U_{\mathrm{eff}}(r)
 =-\frac{q^2a^3}{2r^2(r^2-a^2)}
  +\frac{m v_\infty^2R^2}{2r^2}.
 \label{eq:Ueff}
\end{equation}
The first term is the charge--sphere polarization energy $U(r)$ derived in
Sec.~II~B, whereas the second is the centrifugal term associated with the
conserved angular momentum magnitude $m v_\infty R$.  Thus, the radial part of the motion is equivalent to one-dimensional motion in $U_{\mathrm{eff}}(r)$.
Here this construction provides the link between the image-charge energy and
the subsequent classification of scattering and surface-reaching
trajectories.

Conservation of energy (\ref{eq:energy_cons}) and angular momentum (\ref{eq:momentum1}) gives the local speed:
\begin{equation}
 v^2(r)=v_\infty^2+\frac{q^2a^3}{m r^2(r^2-a^2)}.
 \label{eq:local-speed}
\end{equation}
Because the speed diverges as $r\to a^+$, we check the nonrelativistic condition at the smallest modeled radius $r_*>a$, where $v_{\max}=v(r_*)$:
\begin{equation}
 \frac{v_{\max}^2}{c^2}
 =\frac{v_\infty^2}{c^2}
 +\frac{q^2a^3}{m c^2 r_*^2(r_*^2-a^2)}\ll1.
 \label{eq:nonrelativistic-condition}
\end{equation}
Here, $r_*$ is the distance of closest approach during scattering, or the radius at which we stop integrating a capture trajectory. Near the surface, with $h=r-a\ll a$,
$v^2-v_\infty^2\simeq q^2/(2mh)$, explaining the sharp increase in speed.
Thus Eq.~(\ref{eq:nonrelativistic-condition}) requires
\begin{equation}
h_*=r_*-a \gg \frac{q^2}{2mc^2}
 \label{eq:h-asterics}
\end{equation}
in addition to $v_\infty\ll c$.

\subsection{Dimensionless Formulation}
To make the governing parameters explicit, we scale distances by
the sphere radius $a$ and energies by the characteristic Coulomb
energy $q^2/a$, and define
\begin{equation}
\tau=\frac{r}{a},\qquad
\rho=\frac{R}{a},\qquad
\varepsilon=\frac{mv_\infty^2/2}{q^2/a}.
\end{equation}
The dimensionless effective potential is
\begin{equation}
u(\tau;\varepsilon\rho^2)
=\frac{U_{\mathrm{eff}}}{q^2/a}
=-\frac{1}{2\tau^2(\tau^2-1)}
+\frac{\varepsilon\rho^2}{\tau^2}.
\label{e-rho2}
\end{equation}
The product $\varepsilon\rho^2$ therefore determines the shape of
the effective-potential curve. It does not, however, reduce the
complete dynamics to a one-parameter problem, because the radial
energy equation is
\begin{equation}
\frac{m v_r^2/2}{q^2/a}
+u(\tau;\varepsilon\rho^2)=\varepsilon.
\label{RadialEnergy}
\end{equation}
Consequently, the capture or scattering outcome requires comparison
of the effective potential with the independently specified energy
$\varepsilon$, and the two input parameters $\varepsilon$ and $\rho$
remain independent.

\section{Analysis of the Effective Potential}
\subsection{Charge Motion in a Polarization-Induced Field}

\begin{figure}[!tbp]
\centering
\includegraphics[width=8.6cm]{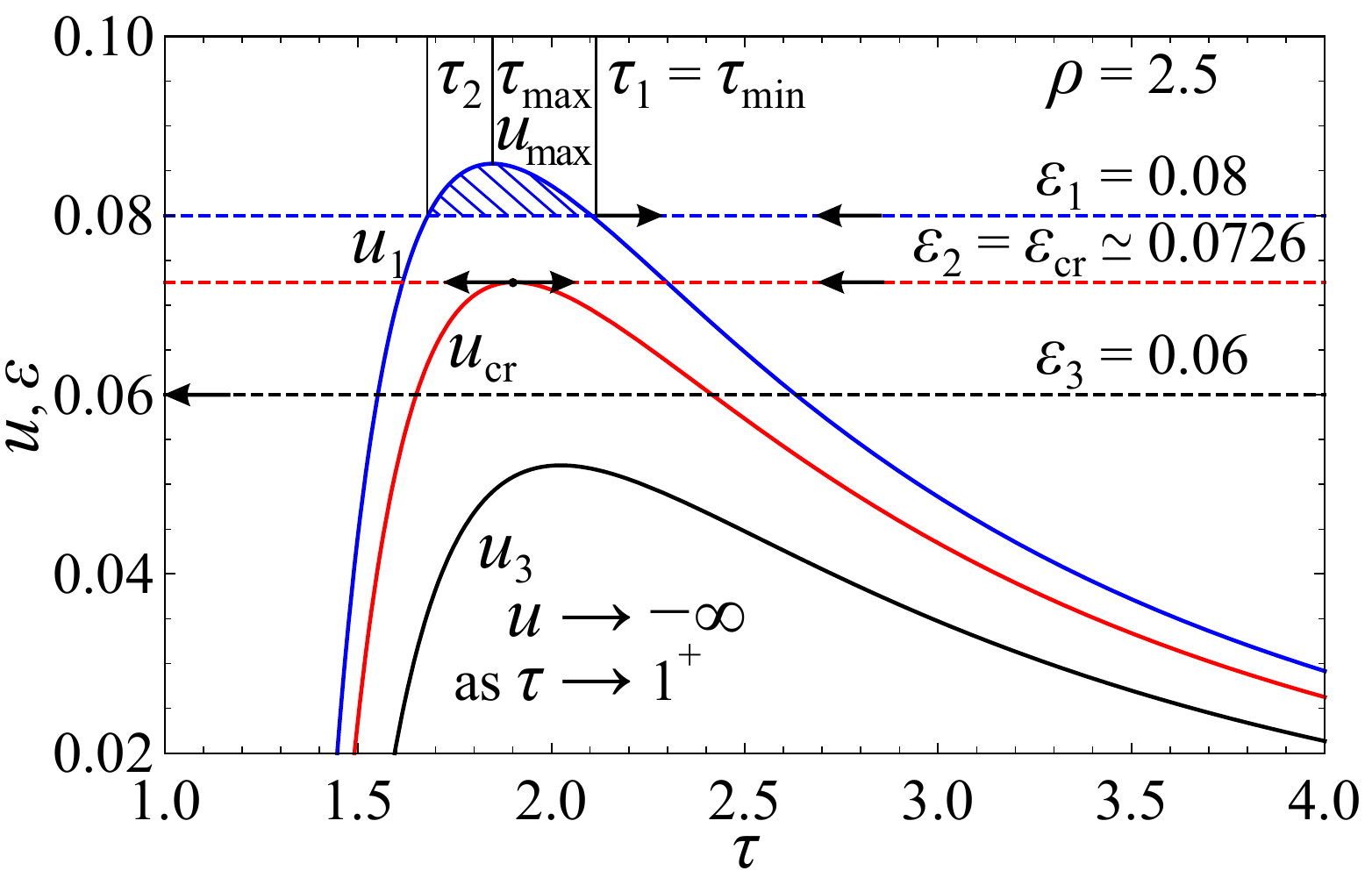}
\caption{Effective potentials
$u_{i}=u(\tau;\varepsilon_{i}\rho^2)$ (solid curves) and the corresponding
conserved total energies $\varepsilon_{\text i}$ (horizontal dashed lines)
for $\rho=2.5$: $\varepsilon_1=0.08$,
$\varepsilon_2=\varepsilon_{\text {cr}}\simeq0.07256236$, and
$\varepsilon_3=0.06$. The quantities $u_{\max}$ and $\tau_{\max}$
denote, respectively, the height and radial position of the maximum
of each effective-potential curve.
For motion in $u_1$, $\tau_1=\tau_{\min}$ is the outer turning
point reached by an incoming charge, whereas $\tau_2$ is the
inner root. At energy $\varepsilon_1$, the allowed inner region
$1<\tau\leq\tau_2$ is separated from infinity by the classically
forbidden interval $\tau_2<\tau<\tau_1$.
At the critical energy, the energy line is tangent
to $u_{\text{cr}}$ at the dot corresponding to the unstable circular orbit,
which the critical incoming trajectory approaches only
asymptotically. For $u_3$, the energy lies above the barrier and the
charge continues inward (capture regime). Arrows on the energy lines
indicate the direction of radial motion; the opposing arrows beside
the dot indicate possible departures from the unstable orbit, not
passage through it along the critical trajectory. }
\label{fig:u}
\end{figure}

The motion of a point charge near an isolated, uncharged conducting
sphere can be analyzed using the energy-conservation equation,
Eq.~(\ref{RadialEnergy}), and the effective potential defined in
Eq.~(\ref{e-rho2}). Figure~\ref{fig:u}
shows three effective-potential curves for an impact parameter
$\rho=2.5$. At fixed impact parameter $\rho=R/a$, changing
$v_\infty$ changes both the incident energy $\varepsilon$ and the
angular momentum magnitude $m v_\infty R$. Thus, each energy must be compared
with a different effective potential and a different centrifugal
barrier. In particular, decreasing the incident energy also lowers
the barrier, so a lower-energy charge can enter the capture regime.

Unlike the Kepler effective potential, each curve in
Fig.~\ref{fig:u} has a maximum but no minimum and therefore supports
no stable bound orbit. Close to the sphere, the polarization
attraction dominates the centrifugal term, and the effective
potential tends to $-\infty$ as $\tau\to1^{+}$.

For $\varepsilon_1=0.08$, the total energy lies below the maximum of
$u_1$. According to Eq.~(\ref{RadialEnergy}), the dimensionless radial kinetic energy
is $\varepsilon_1-u_1(\tau)$. It vanishes at the outer turning point
$\tau_1=\tau_{\min}$, where the radial motion reverses. The incoming
charge therefore reaches its distance of closest approach and is
scattered. In the interval $\tau_2<\tau<\tau_1$, one would have
$u_1>\varepsilon_1$ and hence a negative radial kinetic energy; this
interval is classically forbidden.

For $\varepsilon_3=0.06$, the maximum of $u_3$ lies below the total
energy. Consequently, the radial kinetic energy remains positive as the charge crosses the barrier and continues moving until it reaches the surface. The applicability of the
electroquasistatic model near the surface is discussed in Sec.~IV.

The critical case requires a distinction between the circular orbit
and the trajectory incident from infinity. When
$\varepsilon=\varepsilon_{\text {cr}}$, the energy line is tangent to
$u_{\text {cr}}$ at $\tau_{\text {cr}}=\tau_{\max}(\varepsilon_{\rm cr}\rho^2)$. A charge placed exactly at this radius with the corresponding angular momentum and zero radial velocity would follow the unstable circular orbit. A charge incident from infinity along the critical trajectory does not reach the orbit in finite time; instead,
$\tau\to\tau_{\text {cr}}$ only as $t\to\infty$. Figure~\ref{fig:orbits1} illustrates the motion on either side of this threshold.

\subsection{Key Features of the Polarization Potential}

\subsubsection*{Position and height of the barrier}

Rearranging Eq.~(\ref{e-rho2}) gives
\begin{equation}
\begin{aligned}
u(\tau;\varepsilon\rho^2)
=\frac{1+2\varepsilon\rho^2}{2\tau^2}
  -\frac{1}{2(\tau^2-1)},\qquad \tau>1.
\end{aligned}
\label{eq:III-u}
\end{equation}
The prime below denotes differentiation with respect to $\tau$ at
fixed $\varepsilon\rho^2$, so that we examine one curve at a time:
\begin{equation}
u'(\tau)=-\frac{1+2\varepsilon\rho^2}{\tau^3}
       +\frac{\tau}{(\tau^2-1)^2}.
\label{eq:III-u-prime}
\end{equation}
For $\varepsilon>0$ and $\rho>0$, the condition $u'(\tau_{\max})=0$ gives the radial position of the exterior stationary point,
\begin{equation}
\tau_{\max}
 =\left(1+\frac{1}{\sqrt{1+2\varepsilon\rho^2}-1}\right)^{1/2}.
\label{eq:tau-max}
\end{equation}
This is the only stationary point for $\tau>1$; its negative
curvature is shown below. Substituting $\tau_{\max}$ into
Eq.~(\ref{eq:III-u}) gives the barrier height
\begin{equation}
u_{\max}(\varepsilon\rho^2)
 =\frac{1}{2}\left(\sqrt{1+2\varepsilon\rho^2}-1\right)^2.
\label{eq:u-max_erho}
\end{equation}
For head-on incidence, $\rho=0$, the centrifugal term vanishes and
there is no barrier.

\begin{figure}[!tbp]
\centering
\includegraphics[width=8.5cm]{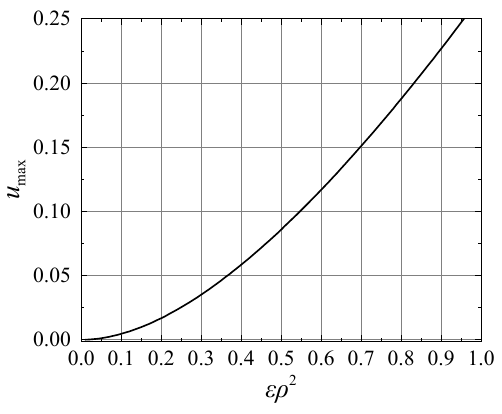}
\caption{Barrier height $u_{\max}$ as a function of
$\varepsilon\rho^2$. Pairs of incident parameters with the same product
have the same effective-potential curve. Their capture or scattering
outcome also depends on the energy level $\varepsilon$.}
\label{fig:u(e-rho2)}
\end{figure}

\begin{figure}[!tbp]
\centering
\includegraphics[width=8.5cm]{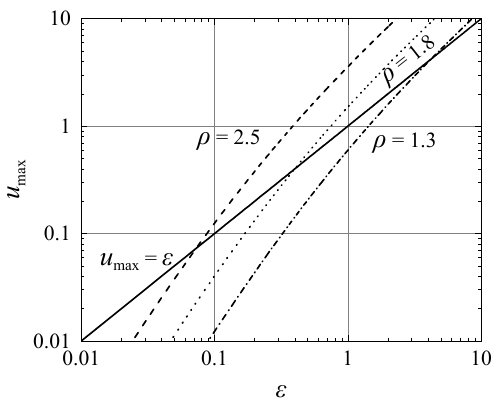}
\caption{Barrier height as a function of incident energy for
$\rho=1.3$ (dash-dotted curve), $1.8$ (dotted curve), and $2.5$
(dashed curve). The solid line is $u_{\max}=\varepsilon$.
Each intersection gives $\varepsilon_{\text {cr}}$ for that impact parameter.
A barrier height below the solid line permits capture; a barrier height
above it produces scattering of a charge incident from infinity.}
\label{fig:umax-ecr}
\end{figure}

Figure~\ref{fig:u(e-rho2)} shows this dependence. To determine whether the charge is captured or scattered, we compare the barrier height with the incident energy $\varepsilon$ (Fig.~\ref{fig:umax-ecr}).

\subsubsection*{Capture threshold and collision cross section}

\begin{figure}[!tbp]
\centering
\includegraphics[width=8.5cm]{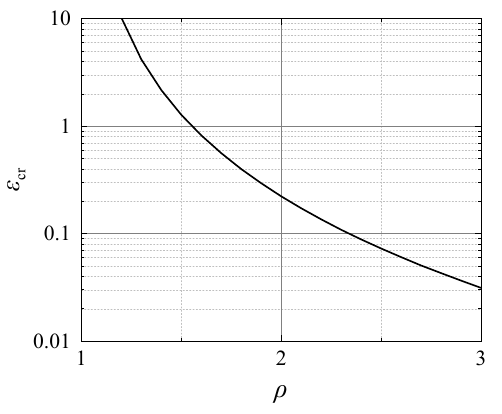}
\caption{Critical energy $\varepsilon_{\text {cr}}(\rho)$ for $\rho>1$.
At a fixed $\rho$, energies below the curve give the capture regime
and energies above it give scattering. On the boundary, the incoming
charge approaches an unstable circular orbit asymptotically.
The threshold tends to infinity as $\rho\to1^{+}$.}
\label{fig:e(rho)}
\end{figure}

At the capture threshold, the incident energy equals the height of the corresponding effective-potential barrier:
\begin{equation}
\varepsilon_{\text {cr}}=u_{\max}(\varepsilon_{\text{cr}}\rho^2).
\label{eq:ecr=umax}
\end{equation}
Substituting Eq.~(\ref{eq:u-max_erho}) into Eq.~(\ref{eq:ecr=umax}) gives the positive solution
\begin{equation}
\varepsilon_{\text{cr}}(\rho)=\frac{2}{(\rho^2-1)^2},
\qquad \rho>1.
\label{eq:ecr-rho}
\end{equation}
Thus a positive threshold exists only for $\rho>1$. At fixed $\rho$
in this range, $0<\varepsilon<\varepsilon_{\text{cr}}$ gives capture,
$\varepsilon>\varepsilon_{\text{cr}}$ gives scattering, and equality gives
critical motion. Figure~\ref{fig:e(rho)} shows this boundary. For
$\rho\leq1$, there is no finite positive threshold, as we confirm
from the turning-point equation below.

Figure~\ref{fig:e(rho)} can also be read at fixed incident energy. Consider a uniform beam of particles incident from infinity parallel to the \(x\) axis, each with energy \(E_\infty=mv_\infty^2/2\). A horizontal line at \(\varepsilon=E_\infty a/q^2\) intersects the threshold curve at the critical impact parameter \(\rho_{\mathrm{cr}}=R_{\mathrm{cr}}/a\). Solving the threshold relation for \(\rho_{\mathrm{cr}}\) gives \(\rho_{\mathrm{cr}}^2=1+\sqrt{2/\varepsilon}\).

In a plane perpendicular to the incident beam, the impact parameter \(R\) is the distance from the beam axis through the sphere center. Particles with \(R<R_{\mathrm{cr}}\) reach the sphere in the ideal model, whereas those with \(R>R_{\mathrm{cr}}\) are scattered. The incident trajectories that lead to a collision thus fill a disk of radius \(R_{\mathrm{cr}}\) in this plane. Its area is the collision cross section,
\[
\sigma(E_\infty)=\pi R_{\mathrm{cr}}^2
=\pi a^2\left(1+\sqrt{\frac{2q^2}{aE_\infty}}\right).
\]
Polarization draws in particles that would otherwise pass outside the sphere, so the collision cross section exceeds the geometric cross section \(\pi a^2\). At low incident energies, \(\sigma\propto E_\infty^{-1/2}\). For \(E_\infty\gg q^2/a\), the cross section approaches the geometric value. Draine and Sutin obtained the same expression for collisions of charged particles with neutral grains.\cite{DraineSutin1987}

\subsubsection*{Turning points}

A radial turning point has $v_r=0$ and hence satisfies the energy
condition
\begin{equation}
u(\tau;\varepsilon\rho^2)=\varepsilon.
\label{eq:u_eff=e}
\end{equation}
With $X=\tau^2-1>0$, substitution of Eq.~(\ref{eq:III-u}) turns
Eq.~(\ref{eq:u_eff=e}) into
$X^2+(1-\rho^2)X+1/(2\varepsilon)=0$.
For $\rho\leq1$, every term on the left is nonnegative and the last
is positive; therefore no turning point exists outside the sphere
at any finite positive energy. Even without polarization, a straight
path with $R\leq a$ would intersect or graze the sphere.

For $\rho>1$, exterior roots exist when
$\varepsilon\geq\varepsilon_{\text{cr}}$:
\begin{equation}
\tau_{1,2}
 =\left[\frac{\rho^2+1
   \pm\sqrt{(\rho^2-1)^2-2/\varepsilon}}{2}\right]^{1/2}.
\label{eq:tau12}
\end{equation}
For $\varepsilon>\varepsilon_{\text{cr}}$, the plus sign gives the outer
turning point $\tau_1=\tau_{\min}$ reached from infinity. Between
$\tau_1$ and $\tau_2$ the motion is forbidden because
$u>\varepsilon$; the allowed inner interval $1<\tau\leq\tau_2$
is therefore inaccessible to that incoming charge.

Using Eq.~(\ref{eq:ecr-rho}), we can also write the radius of the outer turning point as
\begin{equation}
\tau_{\min}(\varepsilon;\varepsilon_{\text{cr}})
 =\left[1+\sqrt{\frac{1}{2\varepsilon_{\text{cr}}}}
  +\sqrt{\frac{1}{2\varepsilon_{\text{cr}}}-\frac{1}{2\varepsilon}}\right]^{1/2},
\label{eq:taumin-e-ecr}
\end{equation}
for $\rho>1$ and $\varepsilon>\varepsilon_{\text{cr}}$.
At the critical energy, the two roots merge at the potential maximum:
\begin{equation}
\tau_1=\tau_2=\tau_{\rm cr}
 =\sqrt{\frac{\rho^2+1}{2}},
\qquad \varepsilon=\varepsilon_{\text{cr}}.
\label{eq:III-critical-radius}
\end{equation}
For $\rho=2.5$, we have $\varepsilon_{\text{cr}}\simeq0.07256236$ and
$\tau_{\rm cr}\simeq1.90394$. This dimensionless radius determines
the circular orbit.
\subsubsection*{Instability of the circular orbit}

We test radial stability by displacing the charge slightly while
keeping its angular momentum fixed. The radial equation of motion,
obtained from Newton's second law and
$m r^2\dot\theta=-m v_\infty R$, is
\begin{equation}
m\frac{d^2r}{dt^2}
 =-\frac{dU}{dr}+\frac{m v_\infty^2R^2}{r^3}
 =-\frac{dU_{\mathrm{eff}}}{dr}.
\label{eq:III-radial-Newton}
\end{equation}
The second term is centrifugal. Using $r=a\tau$ and
$U_{\mathrm{eff}}=(q^2/a)u$ in Eq.~(\ref{eq:III-radial-Newton}) gives
\begin{equation}
\frac{d^2\tau}{dt^2}
 =-\frac{q^2}{m a^3}\,u'(\tau).
\label{eq:III-radial-dimensionless}
\end{equation}
Here $t$ is physical time, and $u'(\tau)$ is the derivative in
Eq.~(\ref{eq:III-u-prime}). Holding the angular momentum fixed also
fixes $\varepsilon\rho^2$.

At the circular orbit, $u'(\tau_{\max})=0$. For a small displacement
$\tau(t)=\tau_{\max}+\delta\tau(t)$, the change in $u'$ is
approximately $u''(\tau_{\max})\delta\tau$. Hence
Eq.~(\ref{eq:III-radial-dimensionless}) becomes
\begin{equation}
\frac{d^2\delta\tau}{dt^2}
 =-\frac{q^2}{m a^3}\,u''(\tau_{\max})\,\delta\tau.
\label{eq:III-linearized}
\end{equation}
The sign of $u''(\tau_{\max})$ determines whether the radial acceleration points back toward the circular orbit after a small displacement. Differentiating Eq.~(\ref{eq:III-u-prime}) once
more, then using $u'(\tau_{\max})=0$, gives
\begin{equation}
u''(\tau_{\max})=-\frac{4}{(\tau_{\max}^2-1)^3}<0.
\label{eq:III-curvature}
\end{equation}
Because the curvature is negative, an outward displacement gives
outward acceleration and an inward one gives inward acceleration:
the orbit is unstable. Equation~(\ref{eq:III-linearized}) has the
solution
\begin{equation}
\delta\tau(t)=A e^{\lambda t}+B e^{-\lambda t},\qquad
\lambda^2=\frac{4q^2}{m a^3(\tau_{\max}^2-1)^3}.
\label{eq:III-perturbation}
\end{equation}
The constants $A$ and $B$ are set by the initial radial displacement
and velocity. In general $A\ne0$, so the displacement grows while
the linear approximation remains valid.

Near the circular orbit, the critical incoming trajectory has
the asymptotic behavior $\delta\tau\propto e^{-\lambda t}$.
It approaches $\tau_{\max}$ only as $t\to\infty$;
a small change in its initial conditions generally introduces
a growing perturbation.

\section{Motion in a Polarization Potential}
\label{sec:motion}

Real-space trajectories illustrate the capture and scattering regimes found
from the effective potential.  Eliminating time from $dr/dt=v_r$ and
$r\,d\theta/dt=v_\theta$ gives
\begin{equation}
\frac{d\tau}{d\theta}=\pm\tau
\sqrt{\frac{\tau^2}{\rho^2}
      +\frac{1}{2\varepsilon\rho^2(\tau^2-1)}-1}, \quad  \rho > 0.
\label{eq:dr/dphi}
\end{equation}
This separable equation admits an implicit solution by quadrature.  Numerical
integration in Cartesian coordinates is convenient because it follows both
branches of a scattering trajectory through a radial turning point without
switching the sign in Eq.~(\ref{eq:dr/dphi}).

\begin{figure*}[!tbp]
\centering
\subfigure{{\includegraphics[width=0.35\textwidth]{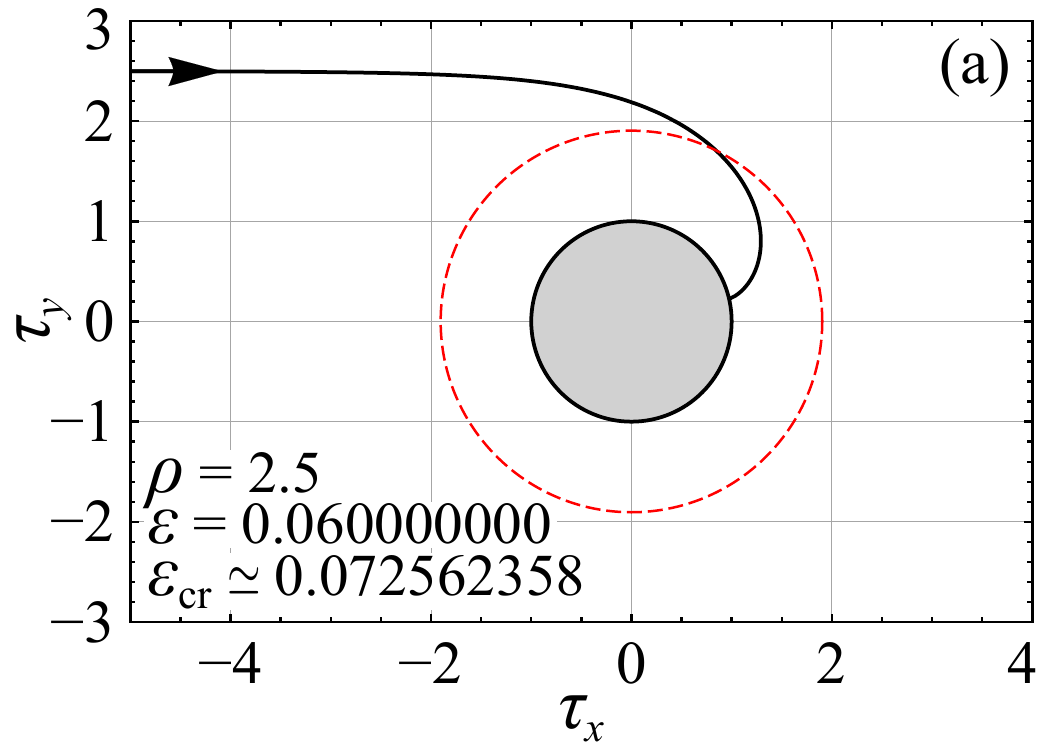}}}
\subfigure{{\includegraphics[width=0.35\textwidth]{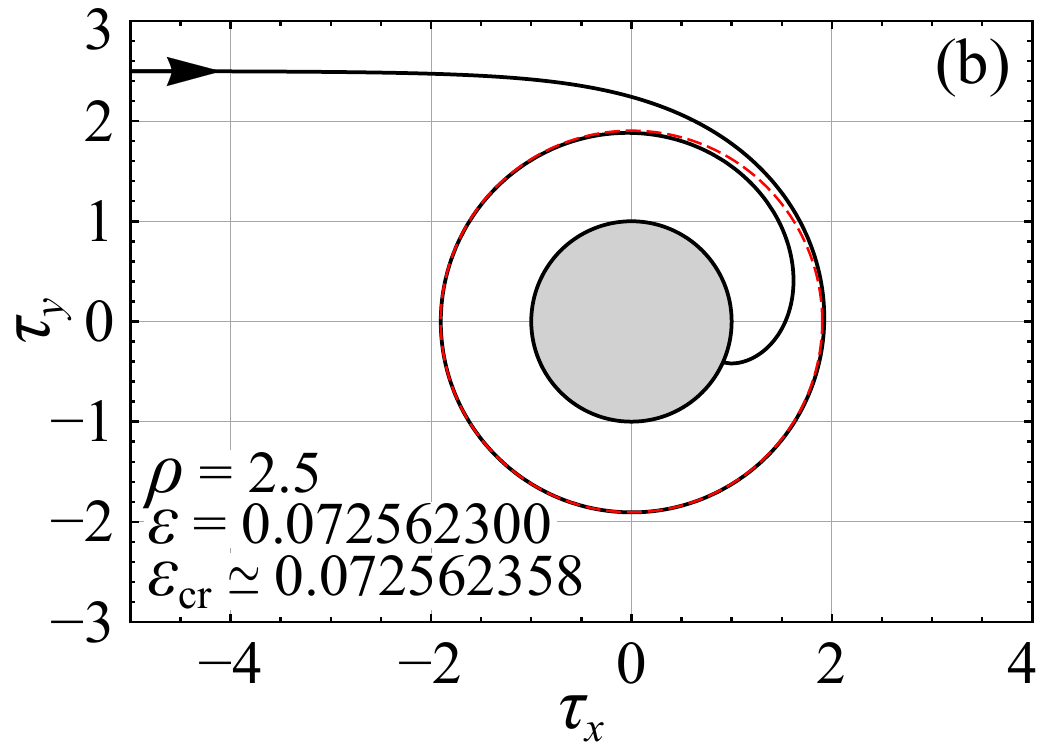}}}\\
\subfigure{{\includegraphics[width=0.35\textwidth]{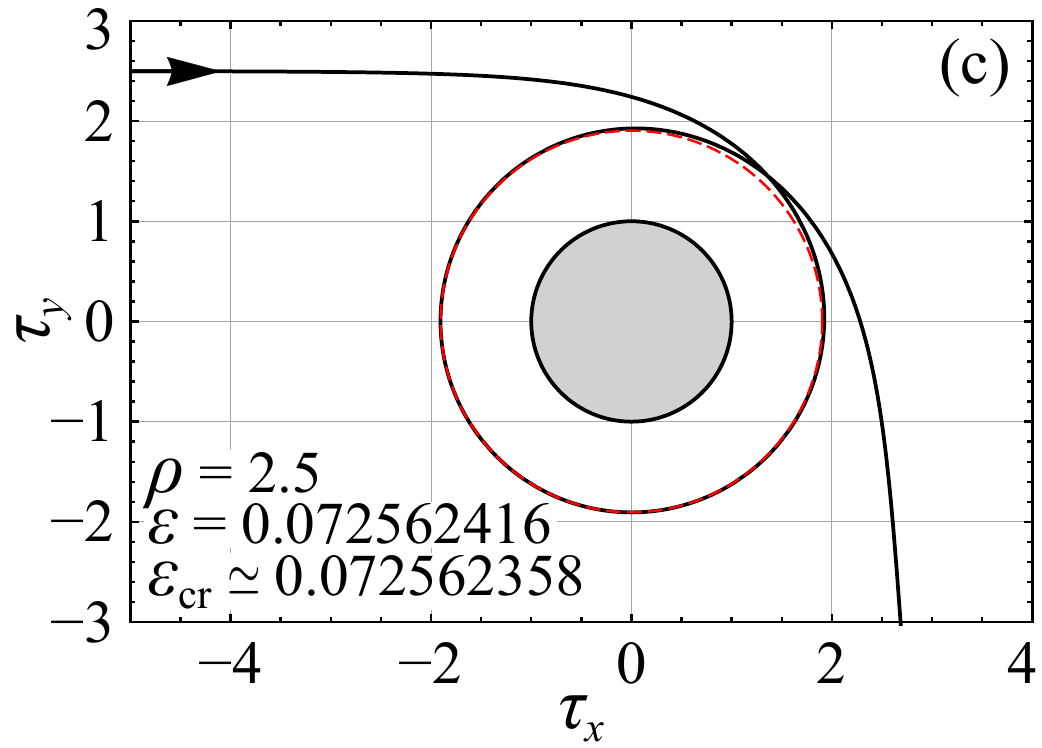}}}
\subfigure{{\includegraphics[width=0.35\textwidth]{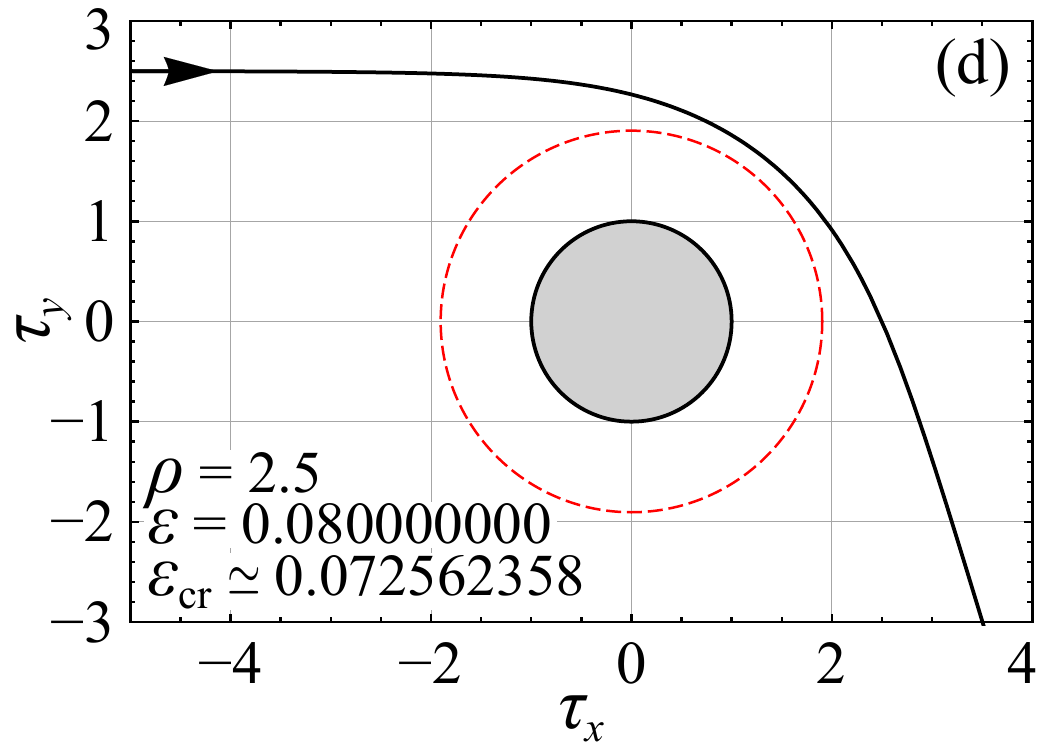}}}
\caption{Calculated point-charge trajectories at $\rho=2.5$ for the
specified energies (a) $0.060000000$, (b) $0.072562300$,
(c) $0.072562416$, and (d) $0.080000000$.  Panels (a) and (b) show capture trajectories, and panels (c) and (d) show scattering trajectories. The analytic threshold is
$\varepsilon_{\text {cr}}=2/(\rho^2-1)^2\simeq0.072562358$. At the threshold, the incoming charge asymptotically approaches the unstable circular orbit of radius
$\tau_{\text {cr}}=\sqrt{(\rho^2+1)/2}\simeq1.904$ (red dashed circle) asymptotically.
Arrows indicate the direction of motion; the shaded disk is the sphere
($\tau\leq1$).  The displayed decimals identify input energies, not the
numerical accuracy of an orbit.}
\label{fig:orbits1}
\end{figure*}

With $\tau_x=x/a$, $\tau_y=y/a$,
$\tau=(\tau_x^2+\tau_y^2)^{1/2}$, and
$\tilde t=t v_\infty/a$, the equations integrated are
\begin{equation}
\frac{d^2\tau_{x,y}}{d\tilde t^2}
=-\frac{2\tau^2-1}{2\varepsilon\tau^4(\tau^2-1)^2} \,
\tau_{x,y}.
\label{eq:New}
\end{equation}
An overdot on a dimensionless coordinate means differentiation with
respect to $\tilde t$; for example,
$\dot\tau_x=d\tau_x/d\tilde t$.  We start the integration near $\tau_x=-20$. We choose $\tau_0=(20^2+\rho^2)^{1/2}$, the radial distance to the free-flight point $(-20,\rho)$, and set the initial conditions at that radius to match the prescribed energy $\varepsilon$ and impact parameter $\rho$ at infinity. Figure~\ref{fig:scheme} labels the initial distance and speed as $r_0$ and $v_0$, respectively.  The incoming data are
\begin{align}
F(s)&=1+\frac{1}{2\varepsilon s^2(s^2-1)}-\frac{\rho^2}{s^2},
\nonumber\\
\theta_0&=\pi-\int_{\tau_0}^{\infty}
\frac{\rho\,ds}{s^2\sqrt{F(s)}},\nonumber\\
\dot\tau_0&=-\sqrt{F(\tau_0)},\qquad
\biggl(\frac{d\theta}{d\tilde t}\biggr)_0=-\frac{\rho}{\tau_0^2}. 
\label{eq:IV-start}
\end{align}
The integral for $\theta_0$ follows from
$d\theta/d\tau=\rho/[\tau^2\sqrt{F(\tau)}]$
and the incoming asymptote $\theta\to\pi$ as $\tau\to\infty$.
The four Cartesian initial conditions are
\begin{align*}
\tau_x(0)&=\tau_0\cos\theta_0,\\
\tau_y(0)&=\tau_0\sin\theta_0,\\
\dot\tau_x(0)&=-\sqrt{F(\tau_0)}\cos\theta_0
                 +\frac{\rho}{\tau_0}\sin\theta_0,\\
\dot\tau_y(0)&=-\sqrt{F(\tau_0)}\sin\theta_0
                 -\frac{\rho}{\tau_0}\cos\theta_0.
\end{align*}
These data preserve both the asymptotic energy and the signed dimensionless angular
momentum $L_z/(mav_\infty) = -\rho$.  At $(\varepsilon,\rho)=(0.06,2.5)$, for example,
$\tau_x(0)\simeq-20.000002$, $\tau_y(0)\simeq2.499987$, and
$\dot\tau_x(0)\simeq1.000025$.  The last two values replace the
uncorrected $\tau_y(0)=2.5$ and $\dot\tau_x(0)=1$.
The correction is small on the scale of Fig.~\ref{fig:orbits1}, but
retaining it makes the finite-start problem consistent with the
specified asymptotic invariants.  In the exact model, choosing another
admissible starting radius samples the same orbit; it merely changes
where numerical integration begins.

To calculate the trajectories, we integrated Eq.~(\ref{eq:New}) using \texttt{NDSolve} in Mathematica using 25-digit working precision, accuracy and precision goals of 15,
and a maximum step of $1/500$ of the integration interval. The trajectory plots are intended to illustrate the analytical
capture and scattering regimes. We repeated the integrations with 20-digit working precision and accuracy and precision goals of 12. At the sampled times, the differences in the computed positions were smaller than the plotted line thickness. We also checked conservation of energy and angular momentum along each trajectory.

For \(\rho>1\) we omit numerical integrations for incident energies satisfying \(|\varepsilon-\varepsilon_{\rm cr}|/\varepsilon_{\rm cr}\leq10^{-8}\). For capture trajectories, we stop the integration at \(\tau_{\rm cut} = 1.01\). Once the charge has crossed the effective-potential barrier, the ideal trajectory has no further radial turning point. The cutoff therefore limits the computed trajectory without changing its classification. The impact itself lies outside the model. A physical collision is therefore expected if short-range corrections preserve the inward motion from the cutoff to the surface. For a scattering trajectory, we continue the integration past the point of closest approach until the radius returns to its initial value. We stop the integration early if $\tau$ falls below $\tau_{\rm cut}$.

The induced surface charge changes on a time scale estimated as
$T_{\rm ch}\sim h_*/v_{\max}$, where $h_*=r_*-a$.
Conservative scale estimates for the electroquasistatic approximation are
\begin{equation}
 \frac{a}{cT_{\rm ch}}\ll1,\qquad
 \frac{t_{\rm resp}}{T_{\rm ch}}\ll1,
 \label{eq:IV-validity}
\end{equation}
where $t_{\rm resp}$ is the characteristic time for the polarization
of the sphere to adjust. These conditions express rapid field propagation
and adiabatic following of the moving charge. With the adopted time-scale estimate, the first inequality
requires $v_{\max}/c\ll h_*/a$, which is more restrictive than
$v_{\max}\ll c$ near the surface. Evaluating the response time, magnetic corrections, and material losses requires knowledge of the conductor's properties. As stated in Sec.~II~A, we assume that the response time is short compared with $T_{\rm ch}$ and that magnetic corrections, material losses, and radiation losses are negligible.

Figure~\ref{fig:orbits1} shows four trajectories calculated at the same impact parameter and four different incident energies. At the critical energy $\varepsilon_{\text{cr}}$, the incoming charge winds around the sphere while its distance from the center approaches the radius of the unstable circular orbit, shown by the red dashed circle in Fig.~\ref{fig:orbits1}. Panels (b) and (c) illustrate the sensitivity to the incident energy: at the same impact parameter, a charge just below the critical energy passes inside this circle and continues inward, whereas a charge just above it turns back and escapes.

\section{Conclusion}

The charge--sphere problem gives students an exercise that connects electrostatics with mechanics. The factor of one half in the
polarization energy emphasizes the distinction between the
induced potential and the energy of the complete system.
The effective-potential analysis shows that varying the incident
speed at fixed impact parameter changes both the total energy
and the centrifugal barrier. It also distinguishes capture
from scattering and demonstrates the instability of the circular
orbit approached asymptotically by the critical incoming trajectory. Polarization increases the collision cross section above the geometric area \(\pi a^2\) by drawing in particles whose incoming trajectories would otherwise miss the sphere. Numerical trajectories illustrate these analytical results.
The nonrelativistic and electroquasistatic
assumptions must hold over the modeled segment; assessing the conductor's response and the material losses requires knowledge of the sphere's material properties. The collision process and its outcome
require additional physics.

\begin{acknowledgments}
We thank the instructors who teach electrodynamics in the Physics Department at Novosibirsk State University. This work reflects our long-standing collaboration with them.
\end{acknowledgments}

\section*{Author Declarations}

\subsection*{Conflict of Interest}

The authors have no conflicts of interest to disclose.

\subsection*{Author Contributions}

B.~A.~K. proposed the study, and both authors wrote the initial draft.
V.~S.~C. carried out the calculations. B.~A.~K. revised and edited the manuscript and prepared the final version of the computer program.

\subsection*{Data Availability}

The data that support the findings of this study are available from
the corresponding author upon reasonable request.

\providecommand{\noopsort}[1]{}\providecommand{\singleletter}[1]{#1}%

\end{document}